\pdfoutput=1
\documentclass[aps,prc,reprint,superscriptaddress,nofootinbib,amsmath,amssymb]{revtex4-2}

\usepackage{graphicx}
\usepackage{booktabs}
\usepackage{bm}
\usepackage{placeins}
\usepackage{tikz}
\usetikzlibrary{arrows.meta}
\usepackage{hyperref}
\hypersetup{hidelinks}

\begin{document}

\title{Sub-keV Nuclear $\beta$-Decay Recoil Spectroscopy: An \emph{In Situ} Probe of Ion--Matter Interactions}

\author{Sergey Vaintraub}
\affiliation{Soreq Nuclear Research Center, Yavne 81800, Israel}

\author{Yonatan Mishnayot}
\affiliation{Soreq Nuclear Research Center, Yavne 81800, Israel}

\author{Guy Ron}
\affiliation{Racah Institute of Physics, The Hebrew University of Jerusalem, Jerusalem 91904, Israel}

\date{December 21, 2026}

\begin{abstract}
Nuclear $\beta$ decay generates an \emph{in situ} population of sub-keV recoiling daughter nuclei whose subsequent femtosecond $\gamma$-ray emission encodes both weak-interaction recoil kinematics and low-energy ion--matter slowing down, without the transport or surface-preparation challenges of ultra-low-energy ion beams. We demonstrate this beamless nuclear-recoil spectroscopy methodology using $^{16}\text{N}$ ($T_{1/2} = 7.13\text{ s}$) produced directly inside a $100~\mu\text{m}$ polytetrafluoroethylene (PTFE, $\text{C}_2\text{F}_4$) foil via the $^{19}\text{F}(n,\alpha)^{16}\text{N}$ reaction. The $^{16}\text{O}^*$ daughters recoiling from the allowed Gamow--Teller $^{16}\text{N}(2^-) \to {}^{16}\text{O}^*(1^-)$ branch (kinetic energies $0\text{--}479\text{ eV}$, mean energy $245\text{ eV}$) emit the $7.115\text{ MeV}$ $\gamma$ ray ($T_{1/2} = 8.3 \pm 0.5\text{ fs}$, mean lifetime $\tau = 11.97 \pm 0.72\text{ fs}$) while traversing $\sim 5.2\text{ \AA}$ in the medium, whereas the concurrent $6.129\text{ MeV}$ ($3^-$, $T_{1/2} = 18.4\text{ ps}$, $\tau = 26.55\text{ ps}$) transition decays entirely at rest and provides an internal zero-broadening reference from the same parent ensemble. Across 28 pulsed-beam runs grouped into three chronological acquisition sessions with a spike-anchored beam-off decay gate and a locked-tail Poisson Hypermet analysis, quadrature subtraction of the instrumental Gaussian core width yields an effective Doppler broadening of $W_D = 1.44 \pm 0.17_{\text{stat+extrap}} \pm 0.06_{\text{meth}}\text{ keV}$ ($\langle W_D^2 \rangle = 2.06 \pm 0.49\text{ keV}^2$), corroborated by an independent pre-summed free-tail analysis ($1.49 \pm 0.27\text{ keV}$) and convolution-exact alternative lineshape fits ($1.37\text{--}1.41\text{ keV}$). This lies $1.8\sigma$ below the unattenuated vacuum width ($1.74\text{ keV}$) and agrees within $0.4\sigma$ ($0.2\sigma$) with the forward-folded ($1.51\text{ keV}$) and raw ($1.47\text{ keV}$) allowed Gamow--Teller ($a_{\beta\nu} = -1/3$) ZBL/SRIM-2013 slowing-down predictions (including the $2.5\%$ $8.872\text{ MeV}$ cascade feeding and validated against 3D discrete binary-collision and $\beta\text{--}\nu\text{--}\gamma$ alignment checks), providing a first order-of-unity consistency check on the recoil-spectrum-weighted stopping power ($\alpha_S = 1.16^{+1.01}_{-0.72}$) where nuclear stopping accounts for $90\%$ of the energy loss. This proof-of-principle demonstration establishes \emph{in situ} $\beta$-recoil $\gamma$-ray spectroscopy as a compact, self-referencing methodology for studying sub-keV nuclear-recoil dynamics relevant to recoil-based $\beta\text{--}\nu$ studies, coherent elastic neutrino--nucleus scattering (CE$\nu$NS), and low-energy ion--solid physics.
\end{abstract}

\maketitle

\section{Introduction}
\label{sec:intro}

The slowing down of sub-keV heavy nuclear recoils ($< 1\text{ keV}$) lies at the intersection of nuclear spectroscopy, fundamental weak-interaction studies, and ion--solid interaction physics, directly affecting Doppler-lineshape analyses, recoil quenching in coherent elastic neutrino--nucleus scattering (CE$\nu$NS) and dark-matter detectors, and microscopic atomic transport in matter. Despite its importance, experimental stopping-power data below $1\text{ keV}$ remain scarce because producing, transporting, and energy-characterizing ultra-low-energy heavy-ion beams is technically difficult. Nuclear decay offers an attractive alternative: when an excited daughter nucleus is populated in flight, its subsequent electromagnetic de-excitation encodes the instantaneous recoil velocity directly in the Doppler-broadened $\gamma$-ray line shape. In nuclear spectroscopy, the Doppler Shift Attenuation Method (DSAM)~\cite{Alexander1965} exploits this principle at high recoil velocities ($v/c \gtrsim 1\%$) to determine femtosecond level lifetimes, and related Doppler methods have pushed recoil sensitivity into the sub-keV regime.

Notably, the Gamma-Ray Induced Doppler Broadening (GRID) technique~\cite{Crespi2018} uses primary $(n,\gamma)$ capture recoils of several hundred eV to study both nuclear lifetimes and interatomic potentials, typically requiring high-flux reactor beams and double-flat-crystal spectrometers. A closely related weak-decay variant, Neutrino-Induced Doppler Broadening (NID)~\cite{Jolie2000}, exploits electron capture in $^{152}\text{Eu}$ with the GAMS4 crystal spectrometer to probe monoenergetic $\sim 3\text{ eV}$ recoils in the lattice-vibration (phonon-creation) regime. Complementary studies have used the $^{10}\text{B}(n,\alpha\gamma)^{7}\text{Li}$ reaction to probe matrix stopping via the $478\text{ keV}$ $\gamma$-line~\cite{Sakai2005}, while recent work has extended nuclear recoil spectroscopy toward the eV scale using cryogenic superconducting tunnel junction (STJ) sensors~\cite{Fretwell2024}.

Here we demonstrate a distinct, compact nuclear-spectroscopy approach that uses nuclear $\beta^-$ decay itself as an \emph{in situ} source of sub-keV heavy ions inside a bulk medium, eliminating ion-beam transport and surface-preparation systematics while requiring only a standard coaxial High-Purity Germanium (HPGe) detector and a portable $14\text{ MeV}$ neutron generator. Unlike GRID, where recoils are initiated by prompt capture $\gamma$ rays in a high-background reactor environment, or NID, where the $Q_{\text{EC}} < 1.022\text{ MeV}$ threshold restricts recoils to a few eV, the $T_{1/2} = 7.13\text{ s}$ $\beta^-$ decay of $^{16}\text{N}$ cleanly separates irradiation from beam-off $\gamma$-ray counting, links the $0\text{--}479\text{ eV}$ recoil-momentum distribution directly to well-known allowed Gamow--Teller $\beta\text{--}\nu$ kinematics, and supplies an internal zero-broadening reference line ($6.129\text{ MeV}$) from the exact same parent population.

At the sub-keV energies probed by $^{16}\text{N} \to {}^{16}\text{O}^*(7.115\text{ MeV})$ recoils ($\langle E_r \rangle = 245\text{ eV}$), energy loss is dominated by nuclear stopping ($S_n$) rather than the velocity-proportional electronic stopping ($S_e$) governing higher energies, and proceeds through discrete screened Coulomb collisions described by the Binary Collision Approximation (BCA)~\cite{Hobler1995}. By measuring the Doppler broadening of the $7.115\text{ MeV}$ $^{16}\text{O}$ $\gamma$-line in polytetrafluoroethylene (PTFE, $\text{C}_2\text{F}_4$) and comparing it with continuous slowing-down, 3D discrete BCA, and $\beta\text{--}\nu\text{--}\gamma$ angular-correlation simulations based on ZBL/SRIM-2013~\cite{Ziegler2010}, we obtain a proof-of-principle experimental constraint on the recoil-spectrum-weighted effective stopping power below $500\text{ eV}$ and establish a general methodology for future high-precision recoil studies.

\section{Experimental Setup}
\label{sec:setup}

\begin{figure*}[tb]
\centering
\includegraphics[width=0.33\textwidth]{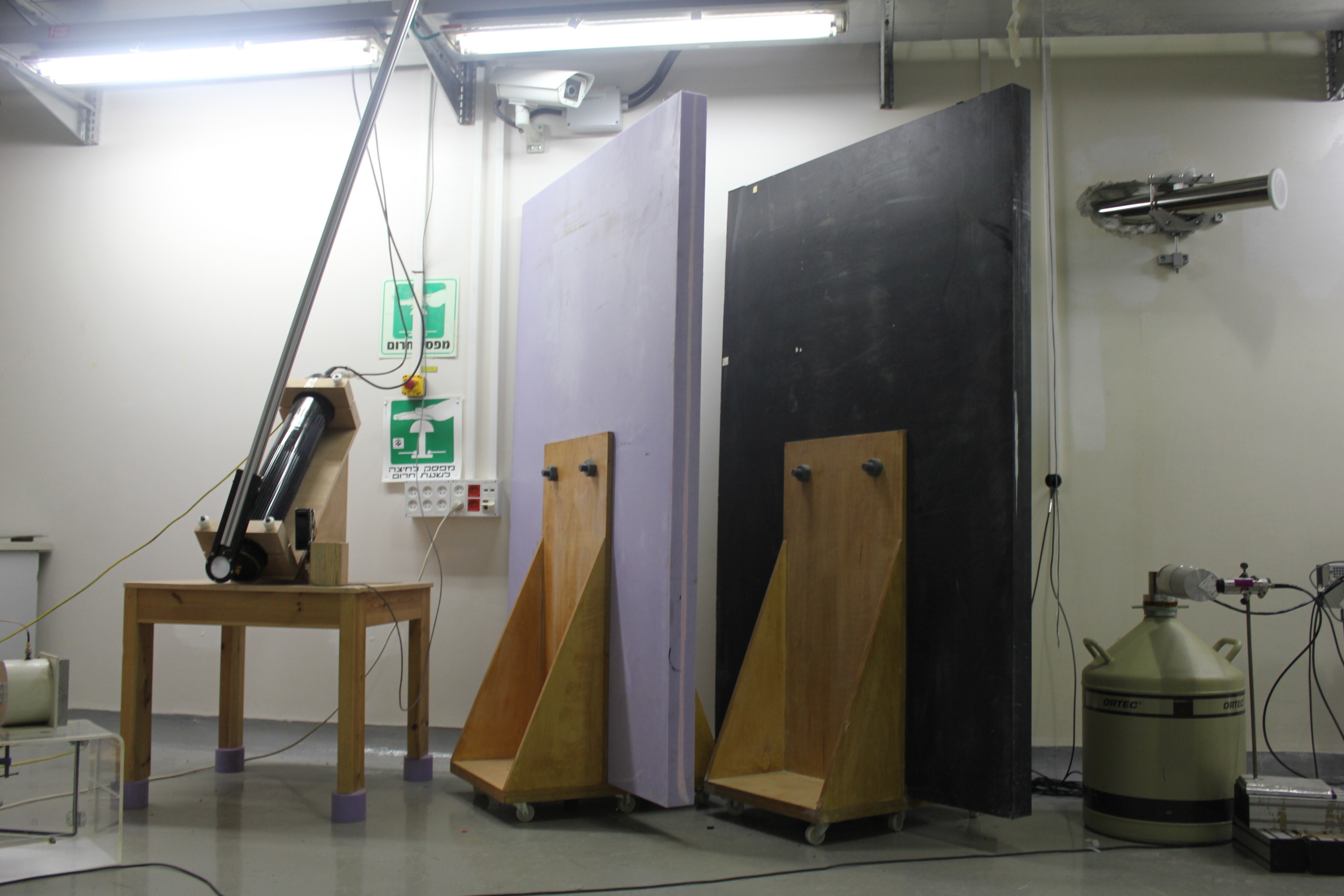}\hfill
\includegraphics[width=0.33\textwidth]{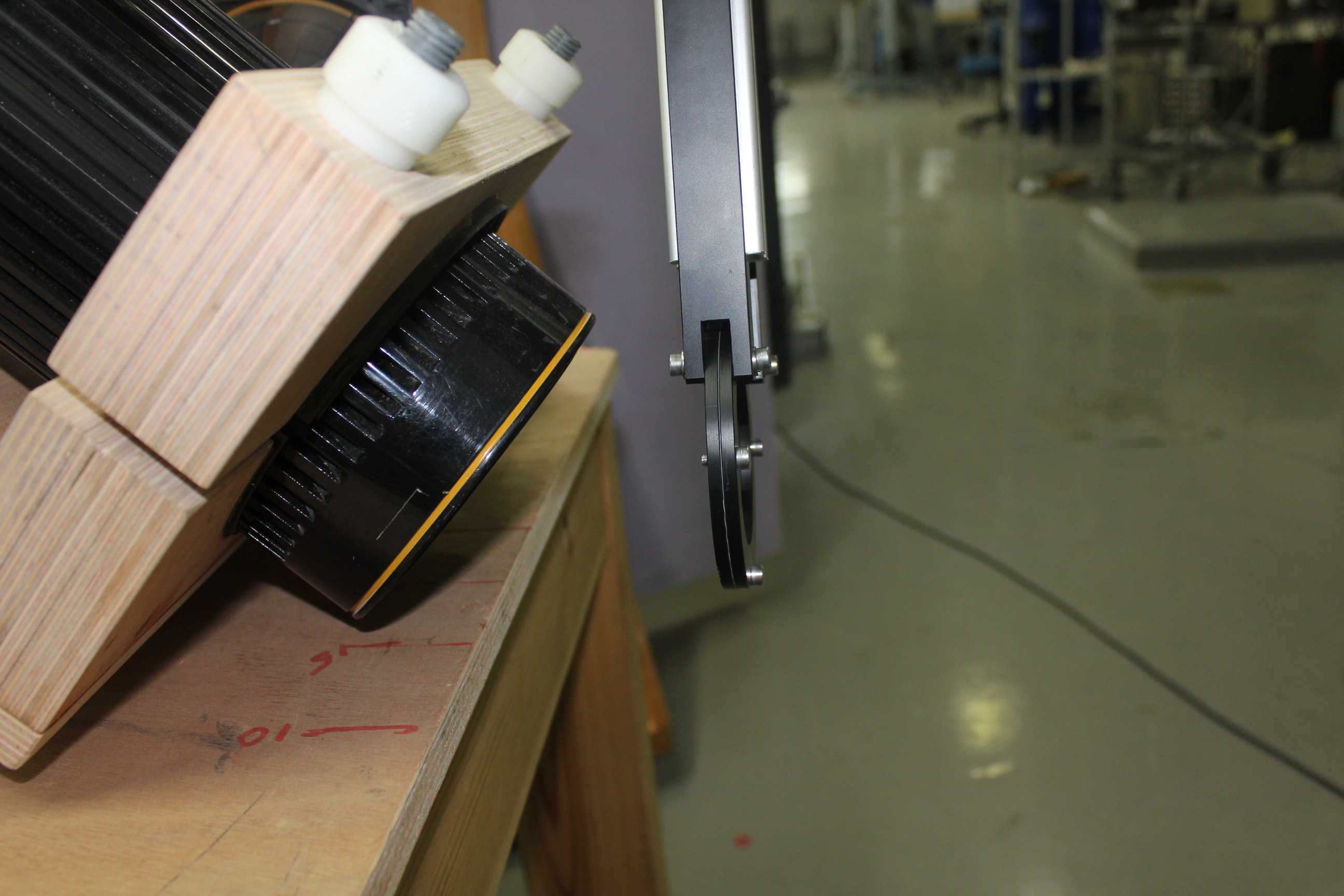}\hfill
\includegraphics[width=0.33\textwidth]{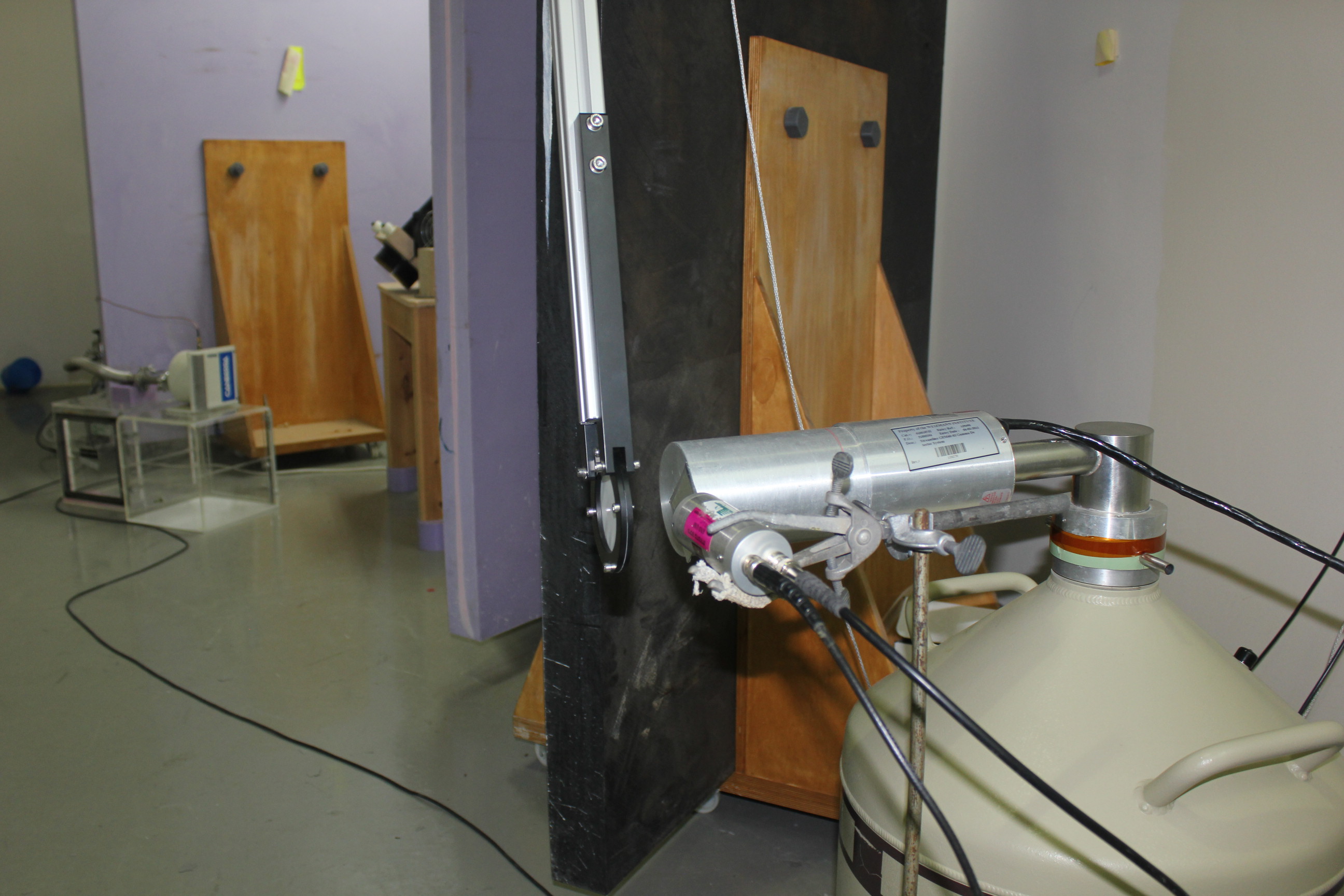}
\caption{Experimental apparatus: (a) overview of the pendulum transport system, the two $10\text{ cm}$ thick portable polyethylene shielding walls (standard polyethylene facing the neutron generator and $5\%$ borated polyethylene facing the detector), and the detector area; (b) $100~\mu\text{m}$ PTFE foil in its ring holder positioned at the ING-031 $14\text{ MeV}$ neutron generator irradiation station; (c) the foil positioned directly in front of the coaxial HPGe detector endcap for beam-off $\gamma$-ray acquisition.}
\label{fig:setup}
\end{figure*}

The experimental arrangement (Fig.~\ref{fig:setup}) employed a $100~\mu\text{m}$ thick PTFE ($\text{C}_2\text{F}_4$, $\rho = 2.2\text{ g/cm}^3$) foil serving simultaneously as the $^{19}\text{F}$ activation target and the stopping medium. Fast $14\text{ MeV}$ neutrons were generated by a VNIIA ING-031 D--T pulsed neutron generator~\cite{ING031} to induce the $^{19}\text{F}(n,\alpha)^{16}\text{N}$ reaction uniformly throughout the optically thin foil ($\lambda_{14\text{ MeV}} \approx 8\text{ cm}$). Because the maximum projected range of a $479\text{ eV}$ $^{16}\text{O}$ ion in PTFE is only $\sim 44\text{ \AA}$ ($4.4\text{ nm}$), the fraction of recoils escaping the $100~\mu\text{m}$ foil surfaces is $< 2 \times 10^{-5}$ ($< 0.002\%$). Over the full campaign ($\sim 6.5\text{ h}$ of cumulative beam-on exposure at ambient room temperature), the integrated $14\text{ MeV}$ neutron fluence in the PTFE foil ($\sim 1\text{--}2 \times 10^{10}\text{ n/cm}^2$) corresponds to an absorbed dose of $< 1\text{ Gy}$ and negligible atomic displacement damage ($\sim 2\text{--}4 \times 10^{-11}\text{ dpa}$), three orders of magnitude below the $\sim 10^3\text{ Gy}$ polymer degradation threshold, ensuring constant bulk target density and stoichiometry. (Each $^{16}\text{N}$ ion stops at the end of its own $\sim\text{MeV}$ $^{19}\text{F}(n,\alpha)$ track and rests for $T_{1/2} = 7.13\text{ s}$---many orders of magnitude longer than picosecond thermal-spike relaxation---before decaying from a locally relaxed site; residual track-end and local C--F bonding nuances are discussed in Section~\ref{sec:discussion}.)

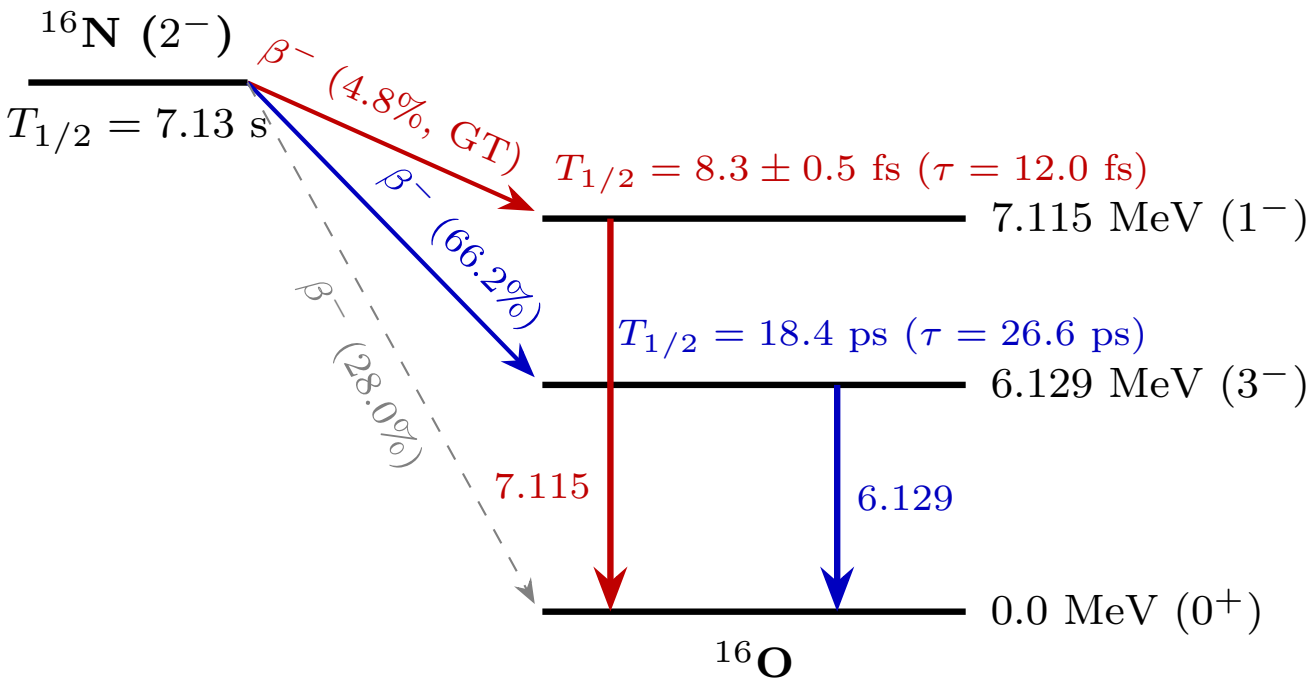
\begin{figure}[t]
\centering
\begin{tikzpicture}[>=Stealth, font=\footnotesize]
  \draw[very thick] (0,3.5) -- (1.45,3.5);
  \node[above] at (0.72,3.55) {\textbf{$^{16}\text{N}$ ($2^-$)}};
  \node[below] at (0.72,3.45) {$T_{1/2}=7.13\text{ s}$};

  \draw[very thick] (3.4,2.6) -- (6.2,2.6);
  \node[right] at (6.25,2.6) {$7.115\text{ MeV}$ ($1^-$)};
  \node[above, font=\scriptsize, text=red!75!black] at (5.45,2.65) {$T_{1/2} = 8.3 \pm 0.5\text{ fs}$ ($\tau = 12.0\text{ fs}$)};

  \draw[very thick] (3.4,1.5) -- (6.2,1.5);
  \node[right] at (6.25,1.5) {$6.129\text{ MeV}$ ($3^-$)};
  \node[above, font=\scriptsize, text=blue!75!black] at (5.65,1.56) {$T_{1/2} = 18.4\text{ ps}$ ($\tau = 26.6\text{ ps}$)};

  \draw[very thick] (3.4,0.0) -- (6.2,0.0);
  \node[right] at (6.25,0.0) {$0.0\text{ MeV}$ ($0^+$)};
  \node[below] at (4.8,-0.08) {\textbf{$^{16}\text{O}$}};

  \draw[->, thick, red!75!black]  (1.45,3.5) -- (3.35,2.65) node[pos=0.45, above, sloped, font=\scriptsize] {$\beta^-$ (4.8\%, GT)};
  \draw[->, thick, blue!75!black] (1.45,3.5) -- (3.35,1.55) node[pos=0.65, above, sloped, font=\scriptsize] {$\beta^-$ (66.2\%)};
  \draw[->, dashed, gray]         (1.45,3.5) -- (3.35,0.05) node[pos=0.52, below, sloped, font=\scriptsize] {$\beta^-$ (28.0\%)};

  \draw[->, very thick, red!75!black]  (3.85,2.6) -- (3.85,0.0) node[pos=0.68, left, font=\scriptsize] {$7.115$};
  \draw[->, very thick, blue!75!black] (5.35,1.5) -- (5.35,0.0) node[midway, right, font=\scriptsize] {$6.129$};
\end{tikzpicture}
\caption{Simplified $\beta^-$-decay scheme of $^{16}\text{N}$~\cite{Tilley1993} showing the direct $\beta^-$ branching ratios and two principal $\gamma$-emitting states in $^{16}\text{O}$: the $7.115\text{ MeV}$ ($1^-$, $T_{1/2} = 8.3 \pm 0.5\text{ fs}$, mean lifetime $\tau = 11.97 \pm 0.72\text{ fs}$) Doppler-broadened transition fed by an allowed Gamow--Teller branch ($Q_\beta = 3.304\text{ MeV}$) and the $6.129\text{ MeV}$ ($3^-$, $T_{1/2} = 18.4\text{ ps}$, $\tau = 26.55\text{ ps}$) internal zero-broadening reference. A weaker $1.06\%$ $\beta^-$ branch to the $8.872\text{ MeV}$ ($2^-$, $T_{1/2} = 125\text{ fs}$) state feeds $7.115\text{ MeV}$ ($2.5\%$ relative intensity) and $6.129\text{ MeV}$ ($1.2\%$) via $1.755$ and $2.742\text{ MeV}$ cascades.}
\label{fig:decay_scheme}
\end{figure}

Gamma rays from $^{16}\text{N}$ decay ($T_{1/2} = 7.13\text{ s}$~\cite{Tilley1993}; Fig.~\ref{fig:decay_scheme}) were recorded with a coaxial ORTEC GEM40-83 HPGe detector. Preamplifier signals were digitized in list mode using a CAEN Mod.~N6781 NIM module~\cite{CAENN6781} integrating four independent 16k digital multichannel analyzers (MCAs) built on a $4 \times 100\text{ MS/s}$, 14-bit waveform digitizer (724 series) with $10\text{ ns}$ timestamp resolution. Two $10\text{ cm}$ thick portable polyethylene walls---a standard polyethylene wall facing the neutron generator followed by a $5\%$ borated polyethylene wall facing the HPGe detector---obstructed the direct line-of-sight between the generator and the crystal to moderate fast neutrons, absorb thermalized neutrons, suppress $(n,n'\gamma)$ background, and mitigate cumulative lattice displacement damage.

A total of 28 production runs were acquired, each lasting approximately $42\text{ min}$ and comprising $\sim 40$ activation--decay cycles of $\sim 62\text{ s}$ total period ($\sim 21\text{ s}$ beam-on irradiation, $\sim 3\text{ s}$ pendulum transfer to the HPGe station, $\sim 30\text{ s}$ beam-off decay acquisition, and $\sim 8\text{ s}$ return and reset). Because both the $6.129$ and $7.115\text{ MeV}$ transitions originate from the same $^{16}\text{N}$ parent population and share identical transport and acquisition weighting, sensitivity to neutron-flux variations and transfer decay losses is strongly suppressed in our relative-width observable (with residual differences in nuclear lifetimes and cascade feeding explicitly modeled in Section~\ref{sec:simulations}). Critically, because the $7.115\text{ MeV}$ $^{16}\text{O}$ state has a half-life of only $T_{1/2} = 8.3 \pm 0.5\text{ fs}$ (mean lifetime $\tau = T_{1/2}/\ln 2 = 11.97 \pm 0.72\text{ fs}$~\cite{Tilley1993}), every $^{16}\text{O}^*$ slowing-down trajectory is completely independent of the irradiation cycle history. To evaluate spectral distortions from direct $\beta^-$ electrons and low-energy scattered photons, archival run IDs are indexed by absorber configuration rather than acquisition date: Runs 1--17 were acquired without lead shielding in front of the HPGe detector, while Runs 18--28 were acquired with a $5\text{ mm}$ thick Pb absorber ($5.67\text{ g/cm}^2$, sufficient to stop all $\beta^-$ electrons emitted in coincidence with the $6.129$ and $7.115\text{ MeV}$ transitions, $Q_\beta = 4.29$ and $3.30\text{ MeV}$ with CSDA ranges $\le 2.9\text{ g/cm}^2$, and to strongly attenuate the $10.42\text{ MeV}$ ground-state branch whose CSDA range is $\sim 6.0\text{ g/cm}^2$, while transmitting $\sim 78\%$ of $7.115\text{ MeV}$ $\gamma$ rays) placed between the PTFE target and the HPGe endcap. Chronologically, the campaign spanned three distinct acquisition sessions separated by multi-day intervals: Session~I (Runs 1--10, no Pb), Session~II (Runs 18--28, with $5\text{ mm}$ Pb, acquired 12 days later), and Session~III (Runs 11--17, with the Pb absorber removed, acquired 16 days after Session~I).

\section{Data Reduction and Lineshape Analysis}
\label{sec:results}

\subsection{Spike-Anchored Beam-Off Decay Gating}
During neutron irradiation, prompt $(n,\gamma)$ capture reactions in surrounding structural materials generate intense high-energy backgrounds---most critically the $^{56}\text{Fe}(n,\gamma)$ single-escape (SE) peak near $7130\text{ keV}$, which overlaps the high-energy flank of the $7.115\text{ MeV}$ $^{16}\text{N}$ photopeak. Across the 28 pulsed-beam runs, simple count-rate thresholding is insufficient because beam-on transients and baseline shifts can leak into the decay window.

\begin{figure*}[tb]
\centering
\includegraphics[width=\textwidth]{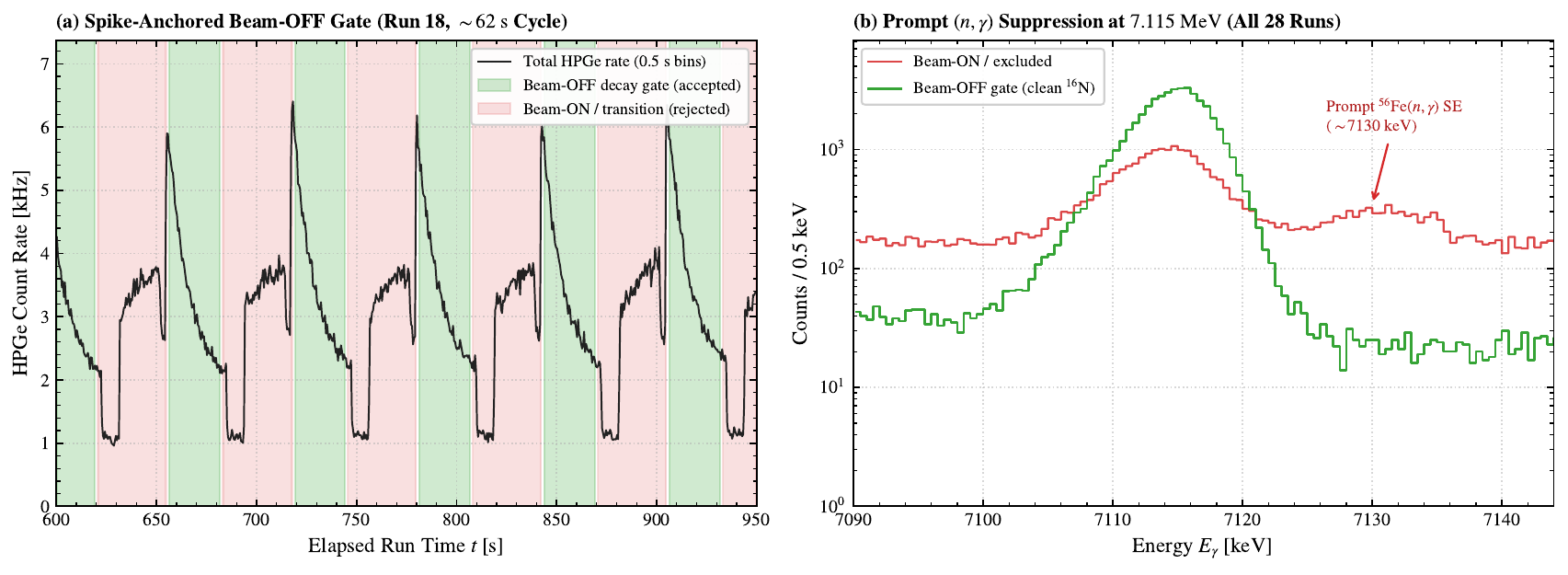}
\caption{(a) Representative $350\text{ s}$ excerpt of the $0.5\text{ s}$ HPGe count-rate trace (Run 18) illustrating the $\sim 62\text{ s}$ pulsed cycle, accepted spike-anchored beam-off decay windows (green), and rejected beam-on/transition intervals (red). (b) Summed calibrated spectra in the $7.115\text{ MeV}$ region across all 28 runs comparing beam-on/excluded events (red) against beam-off gated events (green), showing suppression of the prompt $^{56}\text{Fe}(n,\gamma)$ single-escape interference near $7130\text{ keV}$ below the smooth continuum level.}
\label{fig:on_off}
\end{figure*}

\begin{figure*}[tb]
\centering
\includegraphics[width=\textwidth]{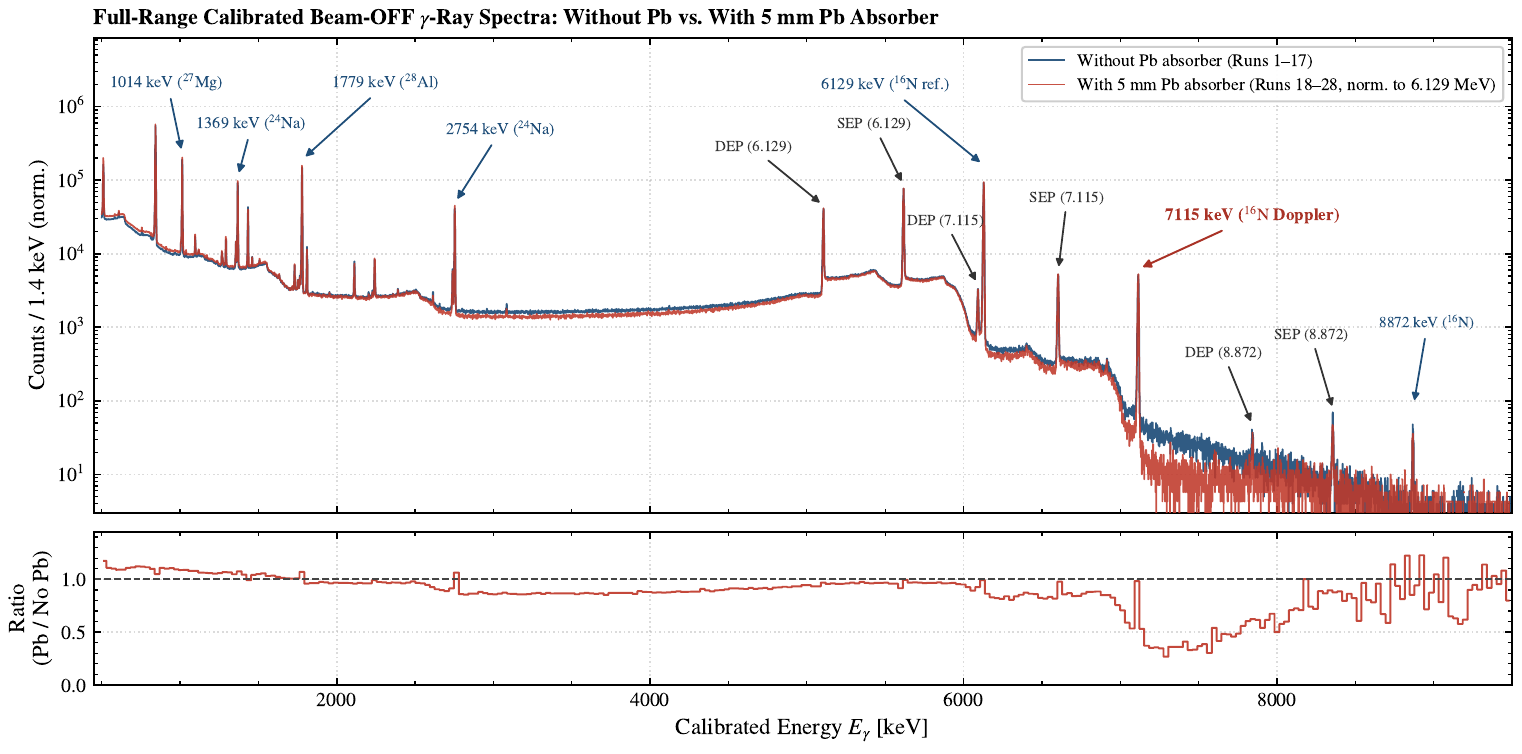}
\caption{Full-range calibrated beam-off $\gamma$-ray spectra ($0.5\text{--}9.5\text{ MeV}$, $1.4\text{ keV}$ bins) comparing Runs 1--17 without Pb ($263.7\text{ min}$ gated live time, blue) and Runs 18--28 with the $5\text{ mm}$ Pb absorber ($177.2\text{ min}$, red, normalized to equal $6.129\text{ MeV}$ full-energy peak area), with the rebinned ratio shown below. The five stopped calibration full-energy peaks ($1014.43$, $1368.63$, $1778.99$, $2754.01$, and $6128.63\text{ keV}$), the Doppler-broadened $7.115\text{ MeV}$ $^{16}\text{N}$ transition, the weaker $8.872\text{ MeV}$ $^{16}\text{N}$ line, and their escape peaks are labeled. The absorber reduces the continuum across $7.15\text{--}7.48\text{ MeV}$ by $65\%$ (ratio $0.35$) while preserving the $^{16}\text{N}$ photopeak lineshapes.}
\label{fig:full_spectrum}
\end{figure*}

We therefore implemented a spike-anchored beam-off decay gate on the $0.5\text{ s}$ event-rate trace of each run (Fig.~\ref{fig:on_off}). Candidate cycle-start spikes are accepted only if they exhibit a sharp rise above the preceding plateau and pre-spike trough, remain elevated over $1\text{--}4\text{ s}$ (rejecting vertical beam-shutoff cliffs), and decay smoothly over $6\text{--}18\text{ s}$ (consistent with $T_{1/2} = 7.13\text{ s}$, rejecting flat post-run steps). Each verified decay window begins $1.0\text{ s}$ after the arrival peak and terminates $1.0\text{ s}$ prior to the next trough drop, upward rate turn, or a $40\text{ s}$ maximum duration. Across all 28 runs ($440.9\text{ min}$ total gated live time), this selection suppresses the prompt $^{56}\text{Fe}(n,\gamma)$ SE interference near $7130\text{ keV}$ below the statistical uncertainty of the smooth $7125\text{--}7140\text{ keV}$ continuum ($< 2\%$ of the ungated SE intensity) while retaining $\sim 70\%$ of clean $^{16}\text{N}$ decay events. The resulting full-range calibrated beam-off spectra comparing Runs 1--17 without Pb and Runs 18--28 with the $5\text{ mm}$ Pb absorber are shown in Fig.~\ref{fig:full_spectrum}, highlighting the five stopped calibration peaks and the $7.115\text{ MeV}$ $^{16}\text{N}$ line.

\subsection{Native-Channel Hypermet Fitting and Session Partitioning}

\begin{figure*}[tb]
\centering
\includegraphics[width=\textwidth]{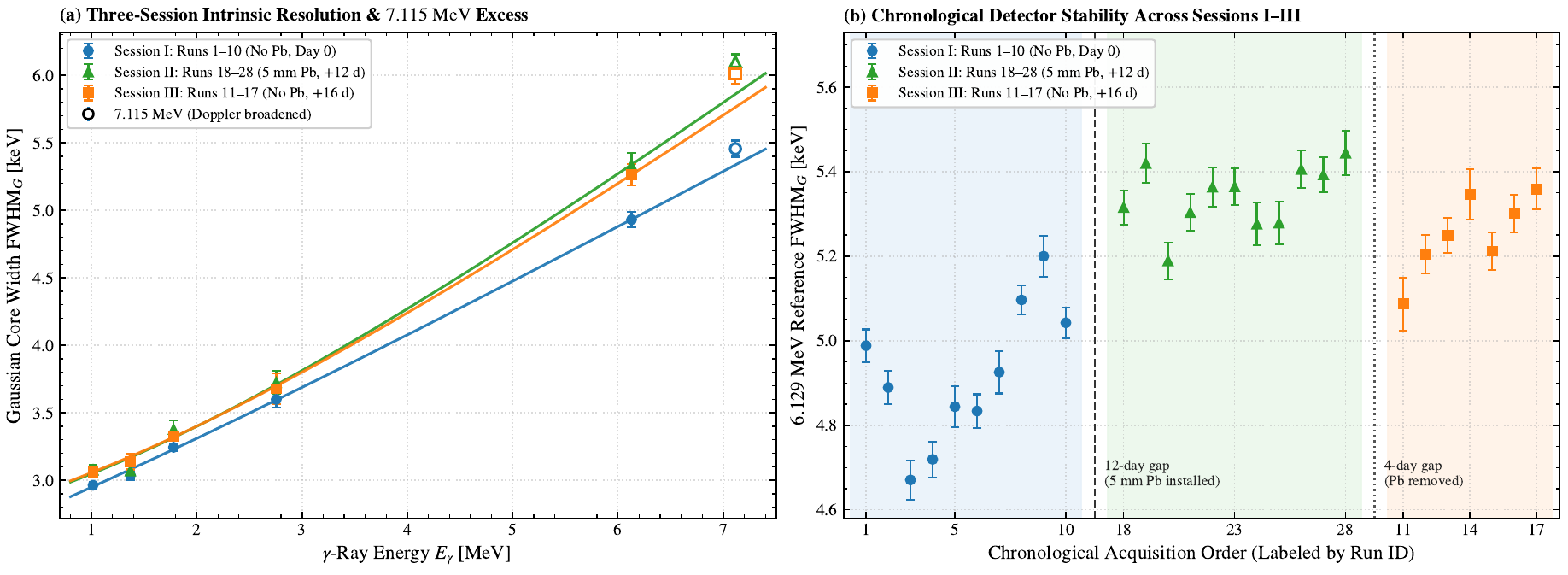}
\caption{(a) Intrinsic Gaussian core resolution $\mathrm{FWHM}_G(E)$ fitted to the five stopped calibration peaks (filled markers) for each of the three chronological acquisition sessions, together with the broadened $7.115\text{ MeV}$ $^{16}\text{N}$ measurements (open markers) lying systematically above the extrapolated curves. (b) Per-run $6.129\text{ MeV}$ internal-reference width $\mathrm{FWHM}_G$ plotted in chronological acquisition order across Session~I (Runs 1--10, no Pb), Session~II (Runs 18--28, with $5\text{ mm}$ Pb, $+12\text{ days}$), and Session~III (Runs 11--17, Pb removed, $+16\text{ days}$), showing the broadening across the 12-day interval and subsequent stability across Pb removal.}
\label{fig:res_regimes}
\end{figure*}

To avoid rebinning artifacts, photopeaks in each run were fitted directly in native ADC channel space via Poisson maximum-likelihood minimization of a Hypermet response function~\cite{Phillips1976}:
\begin{align}
f(x) &= B(x) + A_G \exp\!\left[-\frac{(x-\mu)^2}{2\sigma^2}\right] \nonumber \\
     &\quad + A_G f_{\text{tail}}\, T(x;\mu,\sigma,\beta) + A_{\text{esc}}(x),
\end{align}
where $B(x)$ is a linear-plus-erfc-step continuum, $\mathrm{FWHM}_G = 2.355\,\sigma$ is the Gaussian core width, $T(x;\mu,\sigma,\beta)$ is the exponentially modified Gaussian low-energy tail (relative amplitude $f_{\text{tail}}$, decay length $\beta$) modeling incomplete charge collection, and $A_{\text{esc}}(x)$ accounts for the Ge K X-ray escape peak ($\sim 10.6\text{ keV}$).

Five stopped calibration lines ($1014.43$, $1368.63$, $1778.99$, $2754.01$, and $6128.63\text{ keV}$) established the per-run linear energy calibration and intrinsic detector resolution curve,
\begin{equation}
\mathrm{FWHM}_G(E) = \sqrt{A_i + B E + C E^2},
\label{eq:res_curve}
\end{equation}
where $E$ is in MeV (converted from native ADC channel widths via each run's linear dispersion $dE/d\mathrm{ch}$), $A_i$ [$\text{keV}^2$] captures per-run electronic noise, $B$ [$\text{keV}^2/\text{MeV}$] is the statistical Fano term, and $C$ [$\text{keV}^2/\text{MeV}^2$] parameterizes high-energy charge-collection and ballistic-deficit broadening. The $6.129\text{ MeV}$ escape peaks (DEP at $5.11\text{ MeV}$ and SEP at $5.62\text{ MeV}$) were not included in the full-energy-peak (FEP) resolution curve because single-site pair-production events exhibit systematically narrower charge-collection spread than multi-site FEPs of comparable energy (and both lie below $6.129\text{ MeV}$). Two higher-energy peaks present in the spectra were explicitly evaluated and excluded from the Beam-OFF resolution fit for distinct physical and instrumental reasons:
\begin{itemize}
    \item \emph{True-coincidence summing ($8.872\text{ MeV}$ $^{16}\text{N}$ peak):} Visible in Fig.~\ref{fig:full_spectrum} (and distinct from the weak $2.5\%$ $1.755\text{ MeV}$ cascade feeding into $7.115\text{ MeV}$ modeled in Section~\ref{sec:simulations}), this weak peak suffers from low per-run statistics ($\sim 15\text{ counts/run}$) and is dominated by two-photon true-coincidence summing of the $2.742 + 6.129\text{ MeV}$ cascade (confirmed by its $0.80$ Pb/No-Pb ratio matching $T(2.742\text{ MeV}) = 0.79$). Because the quadratic ballistic-deficit variance of two summed charge clouds scales as $C(E_1^2 + E_2^2)$ rather than $C(E_1 + E_2)^2$, the sum peak is artificially narrower by $\sim 0.8\text{ keV}$ than a single $8.872\text{ MeV}$ photon.
    \item \emph{Pulsed-burst electronic distortion ($7631/7646\text{ keV}$ $^{56}\text{Fe}(n,\gamma)$ doublet):} These prompt thermal-capture lines appear exclusively during Beam-ON intervals, where microsecond D--T neutron bursts induce preamplifier baseline droop and prompt pulse-shape pileup (distinct from intrinsic charge-collection resolution). Dedicated Beam-ON vs.\ Beam-OFF checks confirm $+0.79\text{--}1.23\text{ keV}$ excess broadening on prompt Beam-ON $6.129\text{ MeV}$ and $+1.3\text{--}2.0\text{ keV}$ with a $-3.5\text{ keV}$ centroid shift on the $7631/7646\text{ keV}$ doublet, whereas long-lived $^{24}\text{Na}$ ($2754\text{ keV}$, $T_{1/2} = 15\text{ h}$) decaying predominantly between pulses exhibits no significant broadening.
\end{itemize}

Accordingly, the dataset was partitioned \emph{a priori} by the three chronological acquisition sessions and absorber configurations---strictly independent of the $7.115\text{ MeV}$ data: Session~I (Runs 1--10, no Pb), Session~II (Runs 18--28, with $5\text{ mm}$ Pb, acquired 12 days later), and Session~III (Runs 11--17, Pb removed, acquired 4 days after Session~II), shown in Fig.~\ref{fig:res_regimes}. Inspection of the per-run $6.129\text{ MeV}$ internal-reference width confirms that the high-energy resolution broadened across the 12-day gap between Session~I ($\mathrm{FWHM}_G \approx 4.94\text{ keV}$, $C = 0.18\text{ keV}^2/\text{MeV}^2$) and Session~II ($\sim 5.33\text{ keV}$, $C = 0.31\text{ keV}^2/\text{MeV}^2$), and then remained stable four days later in Session~III ($\sim 5.27\text{ keV}$, $C = 0.29\text{ keV}^2/\text{MeV}^2$) after removing the Pb absorber---consistent with, though not independently diagnosed as, a change in HPGe charge-collection behavior across the 12-day interval (e.g., from thermal cycling or cumulative fast-neutron exposure). Because each session is independently anchored to its own five stopped calibration lines, this three-session partition tracks the actual detector state without mixing disparate lineshapes.

Because free per-run $(f_{\text{tail}}, \beta)$ fits suffer from core--tail local-minimum degeneracy, $(f_{\text{tail}}, \beta)$ were extracted once per session from the high-statistics calibrated sum of the $6.129\text{ MeV}$ peak and locked identically on both the $6.129$ and $7.115\text{ MeV}$ fits within that session. Within each session, $(B, C)$ were fitted jointly across all runs with per-run $A_i$, propagating the full $(A_i, B, C)$ covariance matrix conservatively scaled by $\max(\chi^2/\text{dof}, 1)$ and scaling per-run $D_i$ scatter by the Birge ratio. Because quadrature subtraction carries an error-propagation leverage of $dW_D = (W_G / W_D)\,dW_G \approx 3.4\text{--}5.0$ (roughly $3.9$ combined), constraining $W_D$ relies critically on establishing $W_G(7.115)$. Within Eq.~(\ref{eq:res_curve}), the 5-peak shared-$(B,C)$ covariance constrains $W_G(7.115)$ to $\pm 28\text{--}38\text{ eV}$ per session ($\sim \pm 20\text{ eV}$ combined, yielding the $\pm 0.10\text{--}0.19\text{ keV}$ extrapolation uncertainties in Table~\ref{tab:wd_summary}). Replacing Eq.~(\ref{eq:res_curve}) with an alternative linear-ballistic-deficit parameterization, $\mathrm{FWHM}_G(E) = \sqrt{A + B E} + c E$, shifts $W_G(7.115)$ by $-4$ to $-26\text{ eV}$ across the three sessions ($+0.01$ to $+0.07\text{ keV}$ on $W_D$); because this functional-form choice is correlated across sessions, it is carried separately as an unreduced systematic check in Table~\ref{tab:uncertainty_budget} rather than averaged across sessions. The elevated per-run resolution $\chi^2/\text{dof} = 2.67$ in Runs 1--10 reflects mild run-to-run width drift [Fig.~\ref{fig:res_regimes}(b)] relative to the tight statistical errors of the locked-tail $6.129\text{ MeV}$ fits; this scatter is conservatively absorbed by the $\sqrt{\chi^2/\text{dof}}$ covariance scaling and averages out to $\chi^2/\text{dof} = 1.25$ in the pre-summed cross-check (Table~\ref{tab:wd_summary}).

\subsection{Extracted Doppler Broadening and Systematic Cross-Checks}
For each run $i$, the squared Doppler broadening $D_i = \mathrm{FWHM}_{G,\text{meas}}^2(7.115) - \mathrm{FWHM}_{G,\text{extrap}}^2(7.115)$ was computed and combined via inverse-variance weighting within each session. Combining the three independent sessions yields our primary measurement:
\begin{equation}
\begin{aligned}
W_D &= 1.44 \pm 0.17\text{ keV} \\
\bigl(\langle W_D^2 \rangle &= 2.06 \pm 0.49\text{ keV}^2\bigr),
\end{aligned}
\end{equation}
with an inter-session $\chi^2/\text{dof} = 1.35$ (Table~\ref{tab:wd_summary}).

\begin{table*}[tb]
\centering
\footnotesize
\setlength{\tabcolsep}{1.8pt}
\caption{Summary of the $7.115\text{ MeV}$ recoil broadening ($W_D$) extraction across the three chronological acquisition sessions using the spike-anchored beam-off decay gate. Both the primary per-run shared-$(B,C)$ locked-tail analysis and the pre-summed calibrated free-tail cross-check are listed.}
\label{tab:wd_summary}
\begin{tabular*}{\textwidth}{@{\extracolsep{\fill}}lccccccc@{}}
\toprule
Dataset / Session & $N_{\text{runs}}$ & $B$ & $C$ & Res.\ $\chi^2/\text{dof}$ & $\langle W_D^2 \rangle$ & $W_D$ (stat/extrap) & $W_D$ Total \\
 & & $[\text{keV}^2/\text{MeV}]$ & $[\text{keV}^2/\text{MeV}^2]$ & & $[\text{keV}^2]$ & $[\text{keV}]$ & $[\text{keV}]$ \\
\midrule
\multicolumn{8}{@{}l@{}}{\textit{Primary Analysis: Per-Run Native-Channel Fits (3-Session Locked Tail, $\mathrm{FWHM}_G$)}} \\
Session~I: Runs 1--10 (no Pb, Day~0) & 10 & 1.763 & 0.182 & 2.67 & $1.14 \pm 0.75$ & $\pm 0.29 / \pm 0.19$ & $1.07 \pm 0.35$ \\
Session~II: Runs 18--28 (5~mm Pb, $+12\text{ d}$) & 11 & 1.562 & 0.309 & 1.15 & $2.68 \pm 0.83$ & $\pm 0.23 / \pm 0.10$ & $1.64 \pm 0.25$ \\
Session~III: Runs 11--17 (no Pb, $+16\text{ d}$) & 7  & 1.568 & 0.286 & 0.96 & $2.85 \pm 1.02$ & $\pm 0.28 / \pm 0.11$ & $1.69 \pm 0.30$ \\
\textbf{Combined (3-Session)} & \textbf{28} & --- & --- & \textbf{1.35}$^{\dagger}$ & $\mathbf{2.06 \pm 0.49}$ & --- & $\mathbf{1.44 \pm 0.17}$ \\
\midrule
\multicolumn{8}{@{}l@{}}{\textit{Systematic Cross-Check: Pre-Summed Calibrated Spectra (Free $6.129\text{ MeV}$ Tail, $\mathrm{FWHM}_G$)}} \\
Session~I: Runs 1--10 (no Pb, Day~0) & 10 & 1.736 & 0.184 & 1.25 & $1.32 \pm 1.17$ & $\pm 0.28 / \pm 0.43$ & $1.15 \pm 0.51$ \\
Session~II: Runs 18--28 (5~mm Pb, $+12\text{ d}$) & 11 & 1.419 & 0.318 & 0.15 & $3.27 \pm 1.66$ & $\pm 0.18 / \pm 0.42$ & $1.81 \pm 0.46$ \\
Session~III: Runs 11--17 (no Pb, $+16\text{ d}$) & 7  & 1.251 & 0.327 & 0.36 & $2.93 \pm 1.58$ & $\pm 0.28 / \pm 0.37$ & $1.71 \pm 0.46$ \\
\textbf{Combined (3-Session Sum)} & \textbf{28} & --- & --- & \textbf{0.60}$^{\dagger}$ & $\mathbf{2.23 \pm 0.82}$ & --- & $\mathbf{1.49 \pm 0.27}$ \\
\bottomrule
\multicolumn{8}{@{}l@{}}{\footnotesize $^{\dagger}$ Inter-session $\chi^2/\text{dof}$ across the three independent session measurements.}
\end{tabular*}
\end{table*}

\begin{figure*}[tb]
\centering
\includegraphics[width=0.92\textwidth]{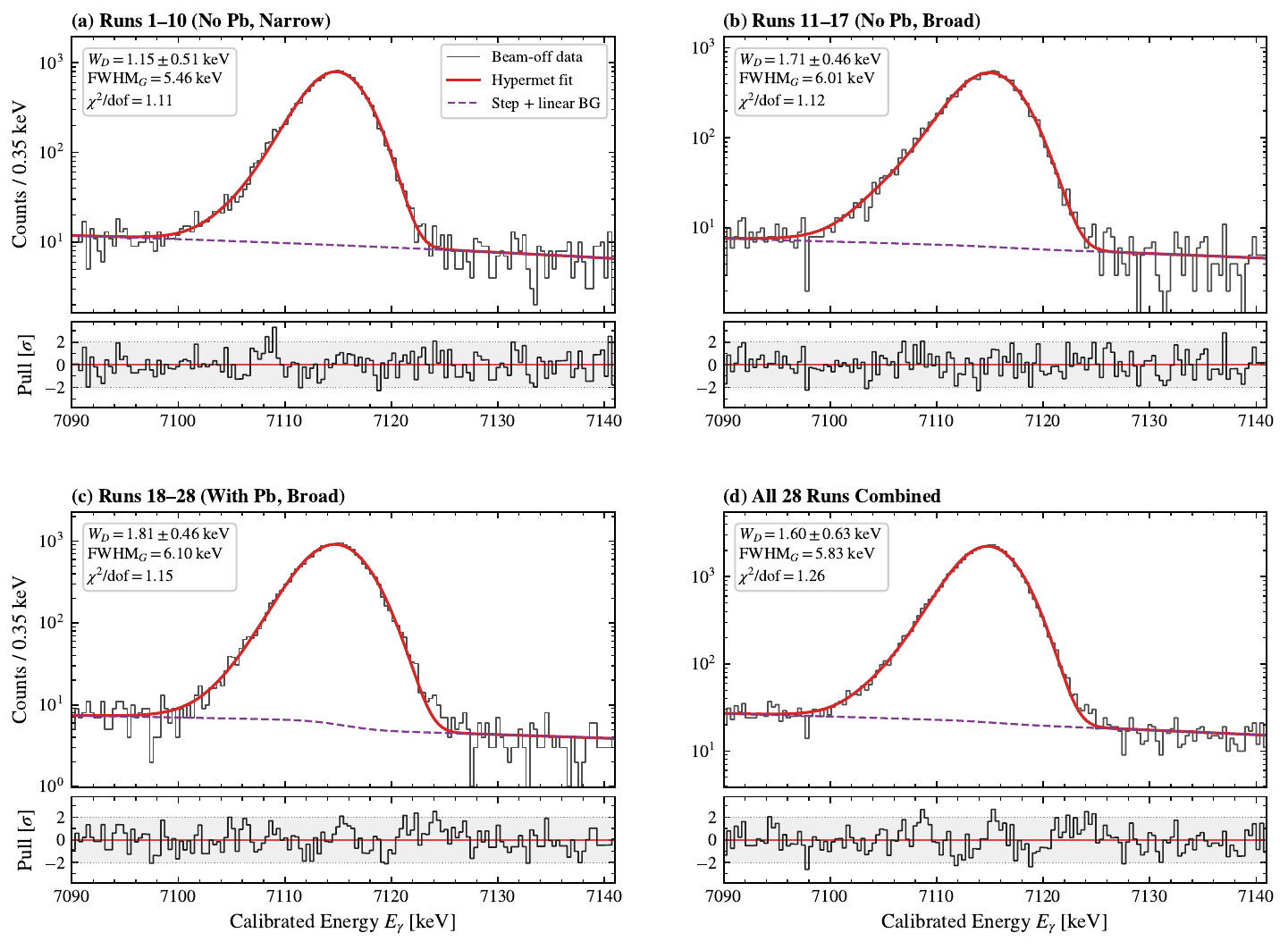}
\caption{Hypermet fits (solid red curves) to the $7.115\text{ MeV}$ $^{16}\text{N}$ photopeak in the summed, event-dithered beam-off spectra ($0.35\text{ keV}$ bins) for (a) Session~I (Runs 1--10, no Pb), (b) Session~III (Runs 11--17, no Pb), (c) Session~II (Runs 18--28, $5\text{ mm}$ Pb), and (d) all 28 runs combined. Dashed purple curves indicate the step-plus-linear background, and the lower subpanels show normalized Poisson residuals within $\pm 2\sigma$. The flat background above $7125\text{ keV}$ confirms the suppression of prompt $^{56}\text{Fe}(n,\gamma)$ single-escape interference near $7130\text{ keV}$ ($\chi^2/\text{dof} = 1.11\text{--}1.15$ per session). The single all-runs fit in panel (d) ($W_D = 1.60 \pm 0.63\text{ keV}$, $\chi^2/\text{dof} = 1.26$) is shown solely as an illustrative diagnostic mixing narrow and broad detector states and is not used in the pre-summed three-session combination reported in Table~\ref{tab:wd_summary} ($1.49 \pm 0.27\text{ keV}$), which combines the independently fitted sessions (a)--(c).}
\label{fig:summed_7115}
\end{figure*}

Four systematic cross-checks confirm the robustness of the extracted $W_D$:
\begin{enumerate}
    \item \emph{Pb-shielding and $\beta^-$ invariance:} Comparing the two consecutive broad-resolution sessions separated by 4 days---Session~II with the $5\text{ mm}$ Pb absorber (Runs 18--28, $1.64 \pm 0.25\text{ keV}$) and Session~III with Pb removed (Runs 11--17, $1.69 \pm 0.30\text{ keV}$)---yields agreement to $0.13\sigma$, confirming that attenuating direct $\beta^-$ electrons and low-energy scattered photons does not bias the extracted Gaussian Doppler width.
    \item \emph{Pre-summed free-tail analysis:} Each run's gated events were calibrated with event-level dithering (median maximum calibration residual $0.093\text{ keV}$) and summed onto a $0.35\text{ keV}$ grid prior to fitting, leaving the $6.129\text{ MeV}$ tail parameters completely free (Fig.~\ref{fig:summed_7115}). The resulting three-session combination, $W_D = 1.49 \pm 0.27\text{ keV}$ (inter-session $\chi^2/\text{dof} = 0.60$), agrees with the primary per-run result to $0.17\sigma$. Including the $0.06\text{ keV}$ method difference in quadrature yields $W_D = 1.44 \pm 0.17_{\text{stat+extrap}} \pm 0.06_{\text{meth}}\text{ keV}$ ($1.44 \pm 0.18\text{ keV}$ total).
    \item \emph{Sensitivity to excluding Runs 1--10:} As a sensitivity check (rather than an alternative primary result), excluding Session~I (Runs 1--10) entirely---which represents the earlier narrower detector state with mild intra-session drift ($\chi^2/\text{dof} = 2.67$)---and combining only the two later sessions (Sessions~II and~III, Runs 11--28) gives $\langle W_D^2 \rangle = 2.75 \pm 0.64\text{ keV}^2$, or $W_D = 1.66 \pm 0.19\text{ keV}$. This shift is statistically compatible with the combined 28-run result ($0.86\sigma$; $1.63\sigma$ from Runs 1--10 alone) and remains consistent with the ZBL/SRIM prediction within $1.0\sigma$.
    \item \emph{Alternative lineshape models and differential-tail check:} To test sensitivity to the peak-shape parameterization under a unified endpoint-bounded background script (Supplemental Material~\cite{SupplementalMaterial}), all five calibration lines and the $7.115\text{ MeV}$ peak in the three pre-summed session spectra were refitted consistently with the amplitude-normalized Hypermet baseline ($1.48 \pm 0.21\text{ keV}$, matching the Table~\ref{tab:wd_summary} pre-summed pipeline's $1.49 \pm 0.27\text{ keV}$) and three area-normalized formulations strictly closed under Gaussian convolution: area-normalized single-tail Hypermet ($1.40 \pm 0.25\text{ keV}$, inter-session $\chi^2/\text{dof} = 1.21$), pure left-skewed exponentially modified Gaussian (EMG, $1.41 \pm 0.23\text{ keV}$, $\chi^2/\text{dof} = 1.17$), and area-normalized two-tail Hypermet ($1.37 \pm 0.25\text{ keV}$, $\chi^2/\text{dof} = 1.01$, with the secondary tail fraction converging to zero in all three sessions). All three convolution-exact models agree within $0.03\text{ keV}$, and their $\sim 0.04\text{--}0.07\text{ keV}$ downward shift relative to the amplitude-normalized Hypermet fits matches the $+0.04\text{ keV}$ amplitude-lock forward-folding offset quantified in Section~\ref{sec:simulations}. As a non-circular check on possible energy dependence of the tail between $6.129$ and $7.115\text{ MeV}$, releasing the single-parameter EMG tail $\beta(7.115)$ completely free leaves Session~II ($5\text{ mm}$ Pb) unchanged ($\beta = 1.85\text{ vs.\ }1.85\text{ keV}$, $W_D = 1.79 \pm 0.41\text{ keV}$) and gives a three-session average of $1.07 \pm 0.46\text{ keV}$ ($\langle\Delta\beta\rangle = +0.08\text{ keV}$, within $0.7\sigma$ of the locked EMG value), whereas a steep high-energy $\beta(E)$ extrapolation ($\Delta\beta \approx +0.34\text{ keV}$) is disfavored by the $7.115\text{ MeV}$ lineshape ($\Delta\chi^2 \approx +33$). A modest 5-peak linear $\beta(E)$ trend ($\Delta\beta \approx +0.15\text{ keV}$) lowers the EMG width to $0.94 \pm 0.39\text{ keV}$, illustrating the one-sided differential-tail leverage of single-anchor extrapolation above $6.129\text{ MeV}$.
\end{enumerate}

\section{Monte-Carlo Slowing-Down Simulations}
\label{sec:simulations}

To connect the measured Doppler broadening $W_D$ to sub-keV ion stopping powers, we model the full $^{16}\text{N} \to {}^{16}\text{O}^*(7.115\text{ MeV})$ recoil kinematics, cascade feeding, nuclear angular correlations, atomic slowing down in PTFE ($\text{C}_2\text{F}_4$, $\rho = 2.2\text{ g/cm}^3$), and detector response convolution.

\begin{figure*}[tb]
\centering
\includegraphics[width=\textwidth]{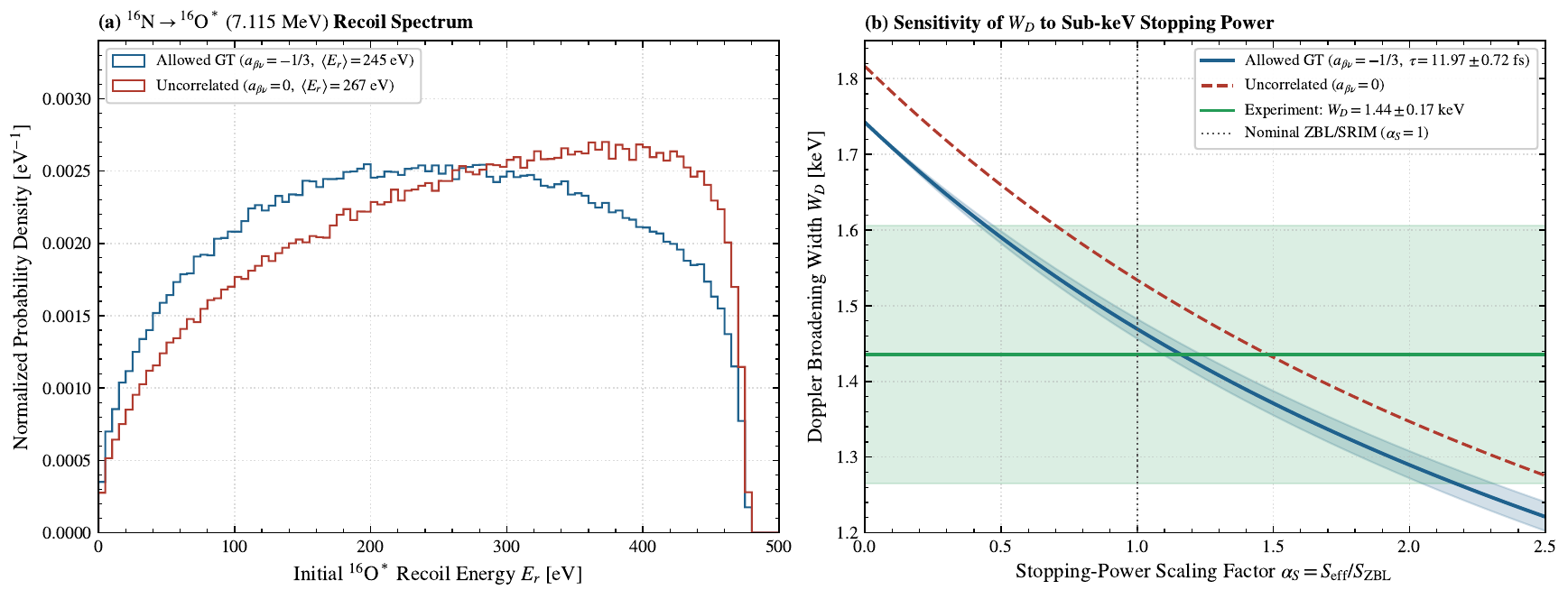}
\caption{(a) Initial $^{16}\mathrm{O}^*$ recoil kinetic-energy distributions for the $^{16}\mathrm{N}(2^-) \to {}^{16}\mathrm{O}^*(1^-, 7.115\text{ MeV})$ $\beta^-$ branch ($Q_\beta = 3.304\text{ MeV}$, $E_{r,\max} = 479\text{ eV}$), comparing the allowed Gamow--Teller angular correlation ($a_{\beta\nu} = -1/3$, solid blue, $\langle E_r \rangle = 245\text{ eV}$) with uncorrelated emission ($a_{\beta\nu} = 0$, dashed red, $\langle E_r \rangle = 267\text{ eV}$). (b) Simulated Doppler broadening $W_D$ ($\tau = 11.97 \pm 0.72\text{ fs}$, including the $2.5\%$ $8.872\text{ MeV}$ cascade feeding) as a function of the stopping-power scaling factor $\alpha_S = S_{\text{eff}} / S_{\text{ZBL}}$ in PTFE ($\text{C}_2\text{F}_4$); the narrow blue band shows the $\pm 6\%$ lifetime uncertainty. The green horizontal line and shaded band denote the experimental measurement, $W_D = 1.44 \pm 0.17\text{ keV}$, which agrees with the nominal allowed-GT ZBL/SRIM prediction ($1.47\text{ keV}$ at $\alpha_S = 1$) within $0.20\sigma$.}
\label{fig:recoil_alphaS}
\end{figure*}

The direct $2^- \to 1^-$ $\beta^-$ transition feeding the $7.115\text{ MeV}$ state ($Q_\beta = 3.304\text{ MeV}$~\cite{Tilley1993}, maximum recoil kinetic energy $E_{r,\max} = 479\text{ eV}$) is an allowed Gamow--Teller decay governed by the differential decay rate
\begin{align}
\frac{d^2\Gamma}{dE_e\, d(\cos\theta_{e\nu})} &\propto F(Z, E_e)\, p_e E_e (Q_\beta - E_e)^2 \nonumber \\
&\quad \times \left(1 + a_{\beta\nu}\frac{v_e}{c}\cos\theta_{e\nu}\right),
\end{align}
where $F(Z, E_e)$ is the relativistic Fermi function and $a_{\beta\nu} = -1/3$ is the Standard Model Gamow--Teller $\beta\text{--}\nu$ angular correlation coefficient. Properly including $a_{\beta\nu} = -1/3$ suppresses parallel $e^-\text{--}\bar{\nu}$ emission and softens the mean initial recoil energy from $267\text{ eV}$ ($a_{\beta\nu} = 0$) to $\langle E_r \rangle = 245\text{ eV}$ [Fig.~\ref{fig:recoil_alphaS}(a)]. In addition, the $1.06\%$ $\beta^-$ branch to the $8.872\text{ MeV}$ ($2^-$, $T_{1/2} = 125\text{ fs}$, $\tau = 180\text{ fs}$) level feeds the $7.115\text{ MeV}$ state via a $1.755\text{ MeV}$ $\gamma$-ray with absolute intensity $I_\gamma = 0.121\%$, accounting for $2.5\%$ of all $7.115\text{ MeV}$ transitions~\cite{Tilley1993}. Because $\tau(8.872) = 180\text{ fs}$ greatly exceeds the $\sim 20\text{ fs}$ slowing time of its low-energy $\beta$ recoil ($\langle E_r \rangle \approx 65\text{ eV}$), this cascade imparts a predominantly monoenergetic $103.3\text{ eV}$ $\gamma$-recoil kick; including this $2.5\%$ component in the simulation reduces $W_D^{\text{th}}$ by only $13\text{ eV}$ ($1.482 \to 1.469\text{ keV}$ at $\alpha_S = 1$). The parallel $2.742\text{ MeV}$ cascade ($1.2\%$ of $6.129\text{ MeV}$ decays) imparts a $252\text{ eV}$ recoil that stops in $\sim 0.3\text{ ps} \ll \tau(6.129) = 26.55\text{ ps}$ and has negligible impact on the $6.129\text{ MeV}$ reference.

In general, for any $\beta$-delayed $\gamma$ transition of rest energy $E_0$ and mean lifetime $\tau$ fed by an initial recoil-speed distribution $P_0(v_0)$ ($0 \le v_0 \le v_{\max}$, fixed by the $\beta\text{--}\nu$ kinematics and cascade branches), the slowed-down velocity trajectory $v(t; v_0)$ maps onto the isotropic first-order Doppler lineshape via
\begin{align}
P_\gamma(\Delta E_\gamma) &= \int_0^{v_{\max}} dv_0\, P_0(v_0)\Bigg[ e^{-t_s(v_0)/\tau}\,\delta(\Delta E_\gamma) \nonumber \\
&\quad + \int_0^{t_s(v_0)} \frac{dt}{\tau}\, e^{-t/\tau}\, \frac{\Theta\!\left(\Delta E_D(t;v_0) - |\Delta E_\gamma|\right)}{2\,\Delta E_D(t;v_0)} \Bigg],
\label{eq:doppler_general}
\end{align}
where $\Delta E_\gamma = E_\gamma - E_0$, $\Delta E_D(t; v_0) = E_0 v(t; v_0)/c$ is the instantaneous maximum Doppler shift, $t_s(v_0)$ is the recoil stopping time in the medium, and $\Theta$ is the Heaviside step function. For each sampled recoil, photon emission times are drawn from an exponential distribution with the ENSDF mean lifetime $\tau = T_{1/2}/\ln 2 = 11.97 \pm 0.72\text{ fs}$ ($T_{1/2} = 8.3 \pm 0.5\text{ fs}$, determined from nuclear resonance fluorescence radiative-width measurements~\cite{Tilley1993} and thus independent of ion stopping-power models). In the continuous slowing-down approximation (CSDA), trajectories are integrated via $dE/dt = -v(E)\,S_{\text{eff}}(E)$ using the Ziegler--Biersack--Littmark (ZBL) universal screened Coulomb potential for nuclear stopping ($S_n$) together with velocity-proportional Lindhard--Scharff electronic stopping ($S_e$) combined via Bragg's rule as implemented in SRIM-2013~\cite{Ziegler2010,Zhang2002}. Introducing a global scaling factor $\alpha_S$ ($S_{\text{eff}}(E) = \alpha_S\, S_{\text{ZBL}}(E)$) maps the recoil-spectrum-weighted effective stopping power onto the observable $W_D(\alpha_S)$ [Fig.~\ref{fig:recoil_alphaS}(b)].

Three dedicated theoretical checks (detailed in the Supplemental Material~\cite{SupplementalMaterial}) validate the CSDA and observable mapping:
\begin{enumerate}
    \item \emph{Discrete 3D Binary Collision Approximation (BCA) vs.\ CSDA:} At $\langle E_r \rangle = 245\text{ eV}$, the initial recoil velocity is $v = 0.544\text{ \AA/fs}$ ($v/c = 1.81 \times 10^{-4}$), corresponding to an unattenuated distance $v\tau = 6.5\text{ \AA}$ and a slowed-down mean path length $\langle x \rangle = 5.2\text{ \AA}$ (median $3.8\text{ \AA}$) in PTFE---spanning $\sim 4$ C--F bond lengths ($\sim 1.32\text{ \AA}$) and $\sim 2.2$ mean interatomic spacings ($L = n_{\text{tot}}^{-1/3} = 2.33\text{ \AA}$). A 3D TRIM-style stochastic BCA simulation using the Biersack--Haggmark ZBL Magic Formula in amorphous $\text{C}_2\text{F}_4$ (which tests collision discreteness rather than molecular C--F bonding) finds that $18\%$ of recoils emit collision-free (mean $2.2$ collisions prior to emission), broadening the recoil-energy spread at emission ($\sigma_E = 121.7\text{ eV}$ vs.\ $107.6\text{ eV}$ for CSDA) while preserving the mean ($172.2$ vs.\ $172.1\text{ eV}$). The raw BCA Doppler width agrees with CSDA to $-2.3\text{ eV}$ ($< 0.2\%$), an alternative Poisson exponential free-flight BCA ($l \sim \mathrm{Exp}(L)$) agrees to $+8.0\text{ eV}$, and forward-folding both full Doppler profiles (excess kurtosis $-0.29$ vs.\ $-0.49$) through a $5.5\text{ keV}$ ($f_{\text{tail}} = 0.10$) HPGe Hypermet fit yields $W_D^{\text{folded}}$ agreeing to $-0.4\text{ eV}$.
    \item \emph{Nuclear alignment ($\beta\text{--}\nu\text{--}\gamma$ triple correlation):} Because $\beta^-$ particles are completely unobserved (integrated over $4\pi$) in this unpolarized $^{16}\text{N}(2^-) \xrightarrow{\text{GT}} {}^{16}\text{O}^*(1^-) \xrightarrow{E1} {}^{16}\text{O}(0^+)$ sequence, pure $\beta\text{--}\gamma$ and $\nu\text{--}\gamma$ correlations vanish identically, while the allowed-GT daughter spin-density trace yields $W(\boldsymbol{\beta}_e,\hat{\mathbf{p}}_\nu,\hat{\mathbf{k}}_\gamma) \propto 1 - \frac{1}{3}(\boldsymbol{\beta}_e\cdot\hat{\mathbf{p}}_\nu) - \frac{1}{10}[(\boldsymbol{\beta}_e\cdot\hat{\mathbf{k}}_\gamma)(\hat{\mathbf{p}}_\nu\cdot\hat{\mathbf{k}}_\gamma) - \frac{1}{3}(\boldsymbol{\beta}_e\cdot\hat{\mathbf{p}}_\nu)]$ with $\boldsymbol{\beta}_e \equiv \mathbf{v}_e/c$. Propagating these exact weights directly into the sampled recoil vector $\mathbf{p}_r = -(\mathbf{p}_e + \mathbf{p}_\nu)$ shifts $W_D$ independently by $-13\text{ eV}$ ($\Delta W_D^2 = -0.039\text{ keV}^2$, $< 0.08\sigma$; $1.482 \to 1.469\text{ keV}$ on the direct GT branch, or $1.456\text{ keV}$ when combined with the $-13\text{ eV}$ $8.872\text{ MeV}$ cascade) at $\alpha_S = 1$.
    \item \emph{Forward-folded Hypermet observable and tail-locking check:} Convolving the exact non-Gaussian Doppler kernel with HPGe Hypermet responses across a $2 \times 2$ grid ($\mathrm{FWHM}_{\text{det}} = 5.2, 5.8\text{ keV}$; $f_{\text{tail}} = 0, 0.15$; $\beta = 3.9\text{ keV}$) and fitting with the identical locked-tail Poisson-MLE pipeline shifts $W_D^{\text{folded}}$ by only $+2.8 / +2.5\text{ eV}$ ($f_{\text{tail}} = 0$) and $+42.7 / +38.9\text{ eV}$ ($f_{\text{tail}} = 0.15$) relative to $2.355\,\sigma_{\Delta E}$. Thus, the forward-folded Hypermet observable corresponding to the nominal raw CSDA prediction ($1.47\text{ keV}$) is $W_D^{\text{folded}} = 1.51\text{ keV}$ (at $f_{\text{tail}} = 0.15$, or $1.50\text{ keV}$ including alignment). Moreover, a common-mode $\pm 20\%$ error in the shared locked tail fraction ($f_{\text{tail}} = 0.08$ or $0.12$ vs.\ true $0.10$) cancels in quadrature subtraction to $\pm 8\text{ eV}$, whereas differential tail variation between $6.129$ and $7.115\text{ MeV}$ is tested directly via the free-$\beta(7.115)$ EMG fits in Section~\ref{sec:results} and the Supplemental Material~\cite{SupplementalMaterial}.
\end{enumerate}

\section{Discussion}
\label{sec:discussion}

Comparing the extracted Doppler broadening ($W_D = 1.44 \pm 0.17\text{ keV}$) against the allowed Gamow--Teller slowing-down model (Fig.~\ref{fig:recoil_alphaS}) provides tentative ($1.8\sigma$) evidence for recoil attenuation of the $^{16}\text{O}^*$ daughters during the $\tau = 11.97 \pm 0.72\text{ fs}$ mean lifetime ($T_{1/2} = 8.3 \pm 0.5\text{ fs}$~\cite{Tilley1993}) of the $7.115\text{ MeV}$ state. In the absence of slowing down ($\alpha_S = 0$), the recoil distribution (including the $2.5\%$ $8.872\text{ MeV}$ cascade) produces a vacuum broadening of $W_D^{\text{vac}} = 1.74\text{ keV}$, lying $1.79\sigma$ above the measured value. Incorporating the nominal ZBL universal nuclear potential and Lindhard--Scharff electronic stopping in PTFE ($\alpha_S = 1$) reduces the raw predicted width to $W_D^{\text{th}} = 1.47\text{ keV}$ ($1.46\text{ keV}$ also including the $-13\text{ eV}$ $\beta\text{--}\nu\text{--}\gamma$ alignment correction) and the like-for-like forward-folded Hypermet observable to $W_D^{\text{folded}} = 1.51\text{ keV}$ (at $f_{\text{tail}} = 0.15$). Both the like-for-like amplitude-normalized comparison ($1.44 \pm 0.17$ vs.\ $1.51\text{ keV}$, $0.41\sigma$; $0.20\sigma$ vs.\ raw $1.47\text{ keV}$) and the convolution-exact EMG / area-normalized Hypermet comparison ($1.40\text{--}1.41 \pm 0.23\text{--}0.25$ vs.\ raw $1.47\text{ keV}$, $0.28\sigma$) show close consistency with the combined nuclear-decay and stopping model.

At the mean recoil energy $\langle E_r \rangle = 245\text{ eV}$, the ZBL+Lindhard--Scharff model predicts a total stopping power of $S_{\text{tot}} = 0.685\text{ MeV}/(\text{mg/cm}^2)$ ($15.1\text{ eV}/\text{\AA}$), of which $90.0\%$ is nuclear stopping ($S_n$) and $10.0\%$ is electronic stopping ($S_e$). Because $W_D$ integrates over the full $0\text{--}479\text{ eV}$ recoil distribution and exponential decay time, scanning the global scaling factor $\alpha_S = S_{\text{eff}} / S_{\text{ZBL}}$ yields an order-of-unity proof-of-principle constraint on the recoil-spectrum-weighted effective stopping power rather than a single-energy point, $\alpha_S = 1.16^{+1.01}_{-0.72}$ ($1\sigma$ interval $[0.44, 2.17]$; $\alpha_S = 1.32^{+1.11}_{-0.77}$ against the forward-folded $1.51\text{ keV}$ curve). The asymmetric upper bound reflects the gradual flattening of $W_D(\alpha_S)$ at higher stopping powers [Fig.~\ref{fig:recoil_alphaS}(b)]. Table~\ref{tab:uncertainty_budget} summarizes the categorized experimental uncertainties and theoretical model inputs separately, showing that statistical and resolution-extrapolation uncertainties ($\pm 0.17\text{ keV}$) dominate over all methodological and modeling effects. Thus, while this proof-of-principle measurement does not uniquely constrain the energy dependence of $S(E)$, it establishes consistency between the measured width and the combined nuclear-decay and ZBL/SRIM-2013 stopping model in PTFE.

\begin{table}[tb]
\centering
\scriptsize
\setlength{\tabcolsep}{2pt}
\caption{Categorized budget separating experimental uncertainties on $W_D$, model-input uncertainties on $W_D^{\text{th}}$ ($\alpha_S = 1$), and biases or sensitivity checks (not combined in quadrature).}
\label{tab:uncertainty_budget}
\begin{tabular*}{\columnwidth}{@{\extracolsep{\fill}}llr@{}}
\toprule
Source & Category & Effect [keV] \\
\midrule
\multicolumn{3}{@{}l@{}}{\textit{Experimental uncertainties ($W_D = 1.44\text{ keV}$)}} \\
Statistics + Eq.~(\ref{eq:res_curve}) extrap. & Primary & $\pm 0.17$ \\
Per-run vs.\ free-tail sum & Method & $\pm 0.06$ \\
\midrule
\multicolumn{3}{@{}l@{}}{\textit{Model-input uncertainties ($W_D^{\text{th}} = 1.47\text{ keV}$ at $\alpha_S = 1$)}} \\
Mean lifetime ($\pm 6\%$)\textsuperscript{a} & ENSDF input & $\mp 0.013$ \\
$8.872\text{ MeV}$ cascade ($2.5\%$) & Included & $-0.013$ \\
\midrule
\multicolumn{3}{@{}l@{}}{\textit{Biases and sensitivity checks}} \\
Res.\ form ($\sqrt{A+BE}+cE$) & Exp.\ check & $+0.01\text{ to }{+0.07}$ \\
Common $f_{\text{tail}}$ ($\pm 20\%$ err.) & Exp.\ check & $\pm 0.008$ \\
Lineshape (EMG/2-tail Hyp.) & Exp.\ check & $-0.07\text{ to }{+0.04}$ \\
Free $\beta(7.115)$ (all/Pb)\textsuperscript{b} & Diff.\ tail & $-0.34/{+0.01}$ \\
$\beta\text{--}\nu\text{--}\gamma$ alignment ($-1/10$) & Model check & $-0.013$ \\
3D BCA (am./Poiss.)\textsuperscript{c} & Model check & $-0.002/{+0.008}$ \\
Forward-folded Hypermet & Obs.\ map & $+0.003\text{ to }{+0.043}$ \\
\bottomrule
\multicolumn{3}{@{}p{\columnwidth}@{}}{\footnotesize \textsuperscript{a} Sign convention ($\mp$): a longer lifetime increases attenuation and lowers $W_D^{\text{th}}$. \textsuperscript{b} Unconstrained free-$\beta(7.115)$ EMG vs.\ locked EMG across all sessions ($1.07 \pm 0.46\text{ keV}$, $0.7\sigma$) and in Session~II with $5\text{ mm}$ Pb ($1.79 \pm 0.41$ vs.\ $1.78 \pm 0.32\text{ keV}$). \textsuperscript{c} Forward-folded amorphous BCA vs.\ CSDA agrees to $-0.0004\text{ keV}$.}
\end{tabular*}
\end{table}

Within the CSDA, the Doppler attenuation depends strictly on the product $\alpha_S\,\tau$ (rendering the two parameters inversely correlated); thus, the $\pm 6\%$ literature uncertainty on the $7.115\text{ MeV}$ level half-life ($T_{1/2} = 8.3 \pm 0.5\text{ fs}$~\cite{Tilley1993}) shifts $W_D^{\text{th}}$ at $\alpha_S = 1$ by only $\mp 0.013\text{ keV}$ (where a longer lifetime increases slowing-down attenuation and lowers $W_D^{\text{th}}$)---less than $0.08\sigma$ of the experimental error---and contributes a subdominant $\pm 6\%$ systematic uncertainty to $\alpha_S$. Because the $7.115\text{ MeV}$ width is anchored by an NRF lifetime independent of ion slowing-down models, there is no circularity in the $\alpha_S\,\tau$ degeneracy. Conversely, fixing $\alpha_S = 1$ illustrates the current insensitivity of a solid-state HPGe measurement to the $\beta\text{--}\nu$ angular correlation: via $W_D^2(a_{\beta\nu}) = 2.352 + 0.575\,a_{\beta\nu}\text{ keV}^2$, the present data yield only an illustrative benchmark of $a_{\beta\nu} = -0.51 \pm 0.85$ ($W_D^{\text{th}} = 1.47\text{ keV}$ for $a_{\beta\nu} = -1/3$ vs.\ $1.59\text{ keV}$ for pure tensor $a_{\beta\nu} = +1/3$), underscoring that a competitive $a_{\beta\nu}$ measurement requires eliminating solid-state stopping altogether in a gas-phase target ($\alpha_S \to 0$). Importantly, in a gas target (e.g., $\text{CF}_4$ at approximately atmospheric pressure, where the stopping time stretches to $\sim 240\text{ ps} \gg 26.55\text{ ps}$), the $6.129\text{ MeV}$ ($67\%$ branch, allowed GT, $Q_\beta = 4.291\text{ MeV}$, $\langle E_r \rangle = 394\text{ eV}$) transition is also unstopped and acquires a vacuum Doppler width of $W_D^{\text{vac}}(6.129) = 1.92\text{ keV}$. Consequently, in a gas-phase experiment the $6.129\text{ MeV}$ line can no longer serve as a zero-broadening internal anchor (external resolution calibration is required), while its $14\times$ higher intensity makes $6.129\text{ MeV}$ itself the primary $a_{\beta\nu}$ observable.

In the normalized comparison between Runs 1--17 ($263.7\text{ min}$ gated live time) and Runs 18--28 ($177.2\text{ min}$; Fig.~\ref{fig:full_spectrum}), inserting the $5\text{ mm}$ Pb absorber suppresses the continuum across $7.15\text{--}7.48\text{ MeV}$ by $65\%$ (Pb/No-Pb ratio $= 0.35$) and across $2.0\text{--}4.5\text{ MeV}$ by $9\%$ (ratio $= 0.91$)---consistent with stopping direct $^{16}\text{N}$ $\beta^-$ electrons and eliminating $\beta^-\text{--}\gamma$ true-coincidence summing---while improving the $7.115\text{ MeV}$ peak-to-background ratio by a factor of $\sim 3$ [Fig.~\ref{fig:summed_7115}(b)--(c)]. Conversely, the normalized continuum rises by $10\%$ in the $0.5\text{--}1.0\text{ MeV}$ band (ratio $= 1.10$) due to external bremsstrahlung from stopped multi-MeV electrons and $511\text{ keV}$ annihilation photons from pair production inside the lead slab. Furthermore, the normalized $7.115\text{ MeV}$ net peak ratio ($1.01$) confirms identical attenuation relative to $6.129\text{ MeV}$, while the energy-independent ratios across the four Al-activation calibration lines ($1.07\text{--}1.11$ from $1014$ to $2754\text{ keV}$) indicate a predominantly stationary endcap/structural origin combined with $\beta^-\text{--}\gamma$ summing-out recovery on the $6.129\text{ MeV}$ reference peak. Despite these substantial changes to the background shape and electron load, the consecutive broad-resolution sessions with $5\text{ mm}$ Pb (Session~II, $1.64 \pm 0.25\text{ keV}$) and without Pb (Session~III, $1.69 \pm 0.30\text{ keV}$) agree to $0.13\sigma$. Within the $\pm 0.25\text{--}0.30\text{ keV}$ single-session statistical precision, this confirms no large bias from direct $\beta^-$ pileup, bremsstrahlung, or continuum shape, while the pre-summed free-tail cross-check ($1.49 \pm 0.27\text{ keV}$) and unconstrained free-$\beta(7.115)$ fit in Session~II ($\Delta\beta = 0.00\text{ keV}$) support the stability of the tail prescription.

Substantial gains in precision are achievable in a follow-up measurement targeting the three dominant contributors to the $\pm 0.17\text{ keV}$ error budget (Table~\ref{tab:wd_summary}): $7.115\text{ MeV}$ statistics, quadrature leverage from the $5.5\text{--}6.0\text{ keV}$ HPGe width ($\sigma_{\text{stat}}(W_D) \propto \mathrm{FWHM}_{\text{meas}}^2 / (W_D\sqrt{N})$), and resolution extrapolation above $6.129\text{ MeV}$ ($dW_D \approx 3.9\,dW_G$). A fast pneumatic shuttle ($\sim 0.5\text{ s}$ transfer, $10\text{--}14\text{ s}$ half-cycles) moving a thicker $1\text{--}2\text{ mm}$ PTFE target ($< 1\%$ self-attenuation) into a fully shielded station with a graded low-$Z$/Pb absorber and higher-efficiency clover HPGe array can increase $7.115\text{ MeV}$ statistics by an order of magnitude while mitigating fast-neutron exposure and resolution drift [Fig.~\ref{fig:res_regimes}(b)] to preserve a core resolution of $\sim 4.3\text{ keV}$. Offline calibration above $7.115\text{ MeV}$ using primary capture lines from a \emph{continuous} moderated neutron source (e.g., AmBe or $^{252}\text{Cf}$ on $^{56}\text{Fe}$ at $7631/7646\text{ keV}$ or $^{35}\text{Cl}$ at $7414/8579\text{ keV}$, avoiding pulsed D--T burst distortion) converts both $\mathrm{FWHM}_G(E)$ and tail-shape $\beta(E)$ extrapolation into direct interpolation. Together, these upgrades would lower $\sigma(W_D)$ to $\sim 0.04\text{ keV}$ ($\sim 20\text{--}25\%$ precision on $\alpha_S$), at which point molecular-dynamics (MD) simulations will be warranted to capture local C--F chemical bonding (including the initial bonded-neighbor geometry at $\sim 1.3\text{ \AA}$ and any residual local track-end modification from the $^{19}\text{F}(n,\alpha)^{16}\text{N}$ implantation) beyond the amorphous ZBL/BCA approximation.

\section{Conclusion}
\label{sec:conclusion}

We have demonstrated a proof-of-principle, beamless \emph{in situ} $\beta$-recoil Doppler-broadening method to probe sub-keV heavy-ion stopping powers using the $^{19}\text{F}(n,\alpha)^{16}\text{N}$ reaction in a $100~\mu\text{m}$ PTFE foil. By combining a spike-anchored beam-off decay gate---suppressing prompt $^{56}\text{Fe}(n,\gamma)$ interference near $7130\text{ keV}$---with a three-session locked-tail Hypermet analysis across 28 pulsed-beam runs, we extracted an effective Doppler broadening of $W_D = 1.44 \pm 0.17_{\text{stat+extrap}} \pm 0.06_{\text{meth}}\text{ keV}$ ($\langle W_D^2 \rangle = 2.06 \pm 0.49\text{ keV}^2$) for the $7.115\text{ MeV}$ ($T_{1/2} = 8.3 \pm 0.5\text{ fs}$, $\tau = 11.97 \pm 0.72\text{ fs}$) $^{16}\text{O}$ transition, corroborated by a pre-summed free-tail cross-check ($1.49 \pm 0.27\text{ keV}$) and convolution-exact alternative lineshape models ($1.37\text{--}1.41\text{ keV}$).

This measurement lies $1.8\sigma$ below the unattenuated vacuum width ($1.74\text{ keV}$) and agrees within $0.4\sigma$ ($0.2\sigma$) with the forward-folded ($1.51\text{ keV}$) and raw ($1.47\text{ keV}$) allowed Gamow--Teller ($a_{\beta\nu} = -1/3$) ZBL/SRIM-2013 predictions (including the $2.5\%$ $8.872\text{ MeV}$ cascade feeding), yielding an order-of-unity proof-of-principle consistency check on the recoil-spectrum-weighted effective stopping power in PTFE ($\alpha_S = 1.16^{+1.01}_{-0.72}$) in a regime where nuclear stopping accounts for $90\%$ of the energy loss at $\langle E_r \rangle = 245\text{ eV}$. 3D discrete BCA simulations, $\beta\text{--}\nu\text{--}\gamma$ triple-correlation calculations, and forward-folded Hypermet fits confirm that collision discreteness, nuclear alignment, and non-Gaussian lineshape effects each remain well below the current experimental uncertainty.

Beyond PTFE, this self-referencing methodology extends naturally to Bragg's-rule and molecular-bonding comparisons across fluorine-bearing liquids and ionic solids, quenching-factor benchmarks for dark-matter and CE$\nu$NS detectors (e.g., $\text{C}_3\text{F}_8$ and $\text{CaF}_2$), and primary knock-on atom studies in fluoride molten salts. Operated in fluorinated gas-phase targets ($\alpha_S \to 0$) with external capture-line resolution calibration, both the $7.115\text{ MeV}$ and intense $6.129\text{ MeV}$ ($W_D^{\text{vac}} = 1.92\text{ keV}$) lines can also serve as vacuum kinematic references or, paired with high-resolution cryogenic microcalorimeters, trap-free $\beta\text{--}\nu$ angular correlation probes. To probe beyond fluorine and oxygen into the $1\text{--}4\text{ keV}$ nuclear-to-electronic stopping transition regime, a promising follow-up is the allowed Gamow--Teller decay $^{12}\text{B} \to {}^{12}\text{C}^*(4.439\text{ MeV})$ ($T_{1/2} = 20.2\text{ ms}$, $\tau \approx 61\text{ fs}$, $\langle E_r \rangle = 2.07\text{ keV}$), where ZBL/SRIM-2013 predicts roughly $40\%$ Doppler attenuation in $\text{B}_4\text{C}$ ($W_D \approx 3.68 \to 2.22\text{ keV}$, $|dW_D/d\alpha_S| \approx 0.68\text{ keV}$). The Soreq Applied Research Accelerator Facility (SARAF)~\cite{Mardor2018}, with its capability to deliver $5\text{--}40\text{ MeV}$ deuteron beams, is well suited for such follow-up studies: its lower-energy range supports direct $^{11}\text{B}(d,p)^{12}\text{B}$ activation using electronic beam pulsing, while the full $5\text{--}40\text{ MeV}$ energy span opens access to additional short-lived $\beta$-recoil emitters and high-intensity fast-neutron activation fields.

\begin{acknowledgments}
We thank our colleagues for their insightful feedback regarding the $^{16}\text{N}$ decay chain and detector calibration. This work was supported by the Pazy Foundation.
\end{acknowledgments}

\section*{Data Availability}
The processed beam-off $\gamma$-ray spectra and analysis scripts supporting the findings of this study are available from the corresponding author upon reasonable request.

\bibliographystyle{apsrev4-2}
\bibliography{references}

\end{document}